\documentclass[preprint,10pt,times]{elsarticle}
\usepackage[T1]{fontenc}
\usepackage[utf8]{inputenc}
\usepackage{amsmath}
\usepackage{caption}
\usepackage{float}
\usepackage{amssymb}
\usepackage{placeins}
\usepackage{graphicx}
\usepackage{geometry}
\usepackage[hidelinks]{hyperref}
\usepackage{tikz}
\usepackage{booktabs,tabularx,array,multirow,placeins}
\newlength{\mosMapHeight}
\newcommand{\mosGraphic}[4]{
  \IfFileExists{#1}{\includegraphics[#2]{#1}}{
    \begingroup\setlength{\fboxsep}{0pt}
    \fbox{\parbox[c][\dimexpr#4-2\fboxrule\relax][c]{\dimexpr#3-2\fboxrule\relax}{
      \centering\scriptsize\detokenize{#1}}}\endgroup}}
\newcommand{\mosPlotPanel}[3]{
  \begin{minipage}[b]{.49\linewidth}
    \centering\hypertarget{#1}{}
    \mosGraphic{#2}{trim=0 0 0 10.5bp,clip,width=\linewidth,height=55.99mm,keepaspectratio}{\linewidth}{43mm}\par
    {\small #3\par}
  \end{minipage}}
\newcommand{\mosMap}[1]{\mosGraphic{#1}{height=\mosMapHeight}{\mosMapHeight}{\mosMapHeight}}
\newcommand{\mosPanel}[3]{
  \begin{minipage}[t]{.40\linewidth}
    \vspace{0pt}\centering\hypertarget{#1}{}#2\par
    {\small #3\par}
  \end{minipage}}
\newenvironment{mosFigureRow}
  {\par\addvspace{1.5mm}\noindent\begin{minipage}{\linewidth}\centering}
  {\end{minipage}\par}
\newif\ifsiatka
\siatkafalse
\tikzset{
  Au/.style={cyan,dashed,line width=.8pt,preaction={draw=black,dashed,line width=1.5pt}},
  AuPlain/.style={cyan,dashed,line width=.8pt},
  profil/.style={white,dashed,line width=.8pt},
  profilPlus/.style={white,line width=.8pt,dash pattern=on 3pt off 2pt,
    preaction={draw=black,line width=1.3pt,dash pattern=on 3pt off 2pt}},
  obszar/.style={black,dashed,line width=.65pt}}
\newcommand{\ramka}[5]{%
  \draw[#1] ({#2-#4/2},{#3-#5/2}) rectangle ({#2+#4/2},{#3+#5/2});}
\newcommand{\mosAnnotatedMap}[2]{%
  \begin{tikzpicture}[x=1mm,y=1mm]
    \node[anchor=south west,inner sep=0,outer sep=0] (img) at (0,0) {\mosMap{#1}};
    \begin{scope}[overlay]
      \clip (img.south west) rectangle (img.north east);
      \ifsiatka
        \draw[step=1mm,white,opacity=.24,line width=.15pt] (0,0) grid (img.north east);
        \draw[step=5mm,white,opacity=.75,line width=.32pt] (0,0) grid (img.north east);
        \foreach \n in {5,10,...,55}{
          \node[fill=black,text=white,inner sep=.5pt,font=\tiny] at (\n,1.3) {\n};
          \node[fill=black,text=white,inner sep=.5pt,font=\tiny] at (1.4,\n) {\n};}
      \fi
      #2
    \end{scope}
  \end{tikzpicture}}
\biboptions{numbers,sort&compress}

\journal{Solid State Communications}

\begin{document}

\begin{frontmatter}


\title{
The influence of AFM ironing on KPFM surface-potential
mapping of monolayer \texorpdfstring{MoS$_2$}{MoS2}
}


\author[affiliation1]{Aleksander Kusz}

\author[affiliation1]{Agata Zielińska\corref{cor1}}
\ead{agata.zielinska@pwr.edu.pl}

\author[affiliation1]{Mariusz Ciorga}

\cortext[cor1]{Corresponding author}


\address[affiliation1]{
Department of Experimental Physics,
Wrocław University of Science and Technology,
Wybrzeże Wyspiańskiego 27,
50-370 Wrocław,
Poland
}


\begin{abstract}
Polymer-assisted transfer of atomically thin transition-metal dichalcogenides (TMDCs) onto a variety of substrates can leave polymer residues on the flake surface. These residues can give rise to local variations in the Kelvin probe force microscopy (KPFM) signal and complicate the interpretation of surface-potential maps. Here, we investigate how atomic force microscopy (AFM) ironing affects the topography and surface potential of mechanically exfoliated monolayer MoS$_2$ transferred from a poly(dimethylsiloxane) (PDMS) stamp onto gold-coated silicon (Au/Si). AFM topography and KPFM maps acquired before and after ironing are compared to determine how the treatment modifies the morphology and electrostatic response of the flakes. The measurements presented here show a decrease in the mean referenced potential in all three examined samples, accompanied by changes in the spatial KPFM contrast. The selected topographic profiles also show a reduced height range and root mean square (RMS) height variation after ironing. These results show that AFM ironing can reduce the influence of transfer residues on KPFM measurements, provided that the ironing conditions are carefully controlled.

\end{abstract}



\end{frontmatter}


\section{Introduction}
\label{sec:introduction}

\subsection{Monolayer \texorpdfstring{MoS$_2$}{MoS2} and its surface properties}
\label{sec:mos2_surface_properties}

Molybdenum disulfide (MoS$_2$) belongs to layered transition-metal
dichalcogenides (TMDC), a group of materials of high interest for electronic and optoelectronic
devices, including field-effect transistors~\cite{radisavljevic_2011,Gupta2019,cao_2023} and photodiodes ~\cite{Li2014,long_2019}. The optoelectronic properties of MoS$_2$ depend strongly
on the number of layers. As the number of layers decreases,
the indirect band gap increases more rapidly than the direct
band gap, leading to a transition from an indirect gap in
bulk MoS$_2$ to a direct gap in the monolayer~\cite{Mak2010}.
The atomic thickness of monolayer MoS$_2$ also makes its
electronic properties particularly sensitive to the substrate
and surface contamination.

Understanding how interfaces affect the electronic properties of MoS$_2$ is important both for designing van der Waals heterostructures~\cite{Geim_2013}, in which layers of different materials are stacked, and for forming electrical contacts to these structures~\cite{Schulman2018,zheng_2021}. In van der Waals heterostructures, band alignment between adjacent layers influences interlayer charge transfer.
For example, Chiu et al.~\cite{Chiu2015} determined a type-II band alignment in a MoS$_2$/WSe$_2$ heterojunction, with the conduction band minimum in MoS$_2$ and the valence
band maximum in WSe$_2$. This arrangement favours the spatial separation of photoexcited electrons and holes into different layers. At a metal--semiconductor contact, band alignment influences charge injection from the electrode into the semiconductor~\cite{Gupta2019}. Kelvin probe force
microscopy (KPFM) maps the contact potential difference
between a conductive probe and the sample~\cite{castanon_2020,zahmatkeshsaredorahi_2025}. With a calibrated
probe and appropriate consideration of electrostatic effects,
these measurements can be used to estimate the local work
function~\cite{fernandez_garrillo_2018,Panchal2013}, providing information relevant to metal--semiconductor contacts. Sohn et al.~\cite{Sohn2017} measured a higher surface
potential for monolayer MoS$_2$ on Au-coated SiO$_2$/Si than
on bare SiO$_2$/Si. Their calculations linked this difference
to an interfacial electric dipole and modified band alignment.
Therefore, KPFM measurements probe the MoS$_2$/substrate structure,
whose response can differ from that of an isolated monolayer.
Pollmann et al.~\cite{Pollmann2021} observed spatial variations in contact potential on monolayer MoS$_2$ exfoliated directly onto polycrystalline Au and related them to local differences in contact with the metal.

Surface preparation can affect the interpretation of KPFM measurements.
Ochedowski et al.~\cite{Ochedowski2014} observed local decreases in
work function of up to 0.15~eV on single-layer MoS$_2$ in areas
containing residues that they attributed to incomplete photoresist
removal. They also found that the work function of the same monolayer
was about 0.04~eV higher on etched SiO$_2$ than on unetched SiO$_2$.
These findings show why both surface residues and the condition of
the underlying substrate matter when interpreting KPFM maps of
transferred flakes.


\subsection{Transfer-related contamination and AFM ironing}
\label{sec:transfer_ironing}

Mechanical exfoliation followed by deterministic dry transfer
allows selected MoS$_2$ flakes to be placed on a target substrate.
Transparent poly(dimethylsiloxane) (PDMS) stamps enable optical
identification and positioning of the flakes. However, contact
with the stamp can leave polymer residues on the transferred
surface. Jain et al.~\cite{Jain2018} reported surface residues
and compressive strain in MoS$_2$ transferred from PDMS.
Bubbles and wrinkles were also observed after transfer.
Using time-of-flight secondary ion mass spectrometry, Tilmann et al.~\cite{Tilmann2023} detected PDMS fragments on exfoliated MoS$_2$ flakes stored in a Gel-Pak container.
Contamination can also be buried between layers. Purdie et al.~\cite{Purdie2018} tracked interfacial blisters as they moved during hot lamination of graphene encapsulated in hexagonal boron nitride (hBN).
Surface residues and material trapped at the flake--substrate
interface can therefore coexist, even when the flake appears
uniform under an optical microscope.

Atomic force microscopy (AFM) ironing involves scanning the surface in a contact mode
under a controlled normal force~\cite{Rosenberger2018}. The tip can displace surface
residues and modify bubbles or wrinkles, potentially improving
contact between the flake and the substrate.
Kim et al.~\cite{Kim2019} observed that large bubbles shrank and smaller bubbles disappeared after contact-mode scanning of MoS$_2$ encapsulated in hexagonal boron nitride (hBN).
Palai et al.~\cite{Palai2023} demonstrated that the outcome
of ironing in van der Waals structures depends on the applied
force: lower forces redistributed surface adsorbates, whereas
higher forces reduced the density of smaller bubbles.
The force must therefore be sufficient to modify the surface
without damaging the flake. Both residue redistribution and changes in flake--substrate
contact can affect the KPFM signal. Comparing potential maps
with the corresponding AFM topography helps establish whether
electrostatic features coincide with wrinkles
or locally flattened regions.

This study investigates how AFM ironing modifies the topography
and surface-potential distribution of monolayer MoS$_2$
transferred from PDMS onto Au/Si substrates. AFM and KPFM
measurements before and after ironing are compared to assess
whether the treatment partially clears selected regions of
polymer residues and modifies the flake--substrate contact.
The aim is to clarify how these changes affect the interpretation
of KPFM measurements on transferred MoS$_2$.


\section{Results and discussion}
\label{sec:results}

\subsection{Sample preparation}
\label{sec:sample_preparation}

Three samples were prepared by deterministic dry transfer of
mechanically exfoliated MoS$_2$ onto gold-coated silicon substrates
using a viscoelastic stamp~\cite{CastellanosGomez2014}. For each
sample, flakes were exfoliated from a bulk MoS$_2$ crystal with
adhesive tape and transferred onto a PDMS
stamp. The flakes were examined under an optical microscope while
still on the stamp. Monolayer candidates were selected by their
optical contrast in relation to the surrounding PDMS.

The used substrates were parts of $0.5~\mathrm{mm}$ silicon wafers with a
$100~\mathrm{nm}$ layer of Au evaporated on the top. For each transfer, the Au surface
was first cleaned with isopropanol and dried with nitrogen blow. The PDMS stamp was then positioned so that the selected flake came into contact with the cleaned Au surface. With the flake in contact with the Au, the
substrate was heated to $60\,^{\circ}\mathrm{C}$. The stamp was
then detached, leaving the flake on the gold surface.

After stamp removal, each sample was heated to
$160\,^{\circ}\mathrm{C}$ for approximately $5~\mathrm{min}$ to
increase adhesion of the flake to the Au layer. The exposed Au
adjacent to each flake provided a local comparison region for
the subsequent KPFM measurements.

\subsection{AFM ironing and KPFM measurements}
\label{subsec:afm_kpfm}

Before ironing, AFM topography and KPFM maps were acquired
over areas containing the MoS$_2$ flake and the adjacent Au
substrate. Selected areas were then ironed in a contact mode using a biosphere
B50-NCH probe (nanotools GmbH). The probe carries a diamond-like
carbon sphere with a nominal radius of $50~\mathrm{nm}$ at the end
of the tip. During ironing, the sphere was in contact with the
MoS$_2$ surface as the probe was scanned laterally. The silicon
cantilever had a nominal spring constant of $40~\mathrm{N\,m^{-1}}$.
The normal force was increased in steps within the range
of $120$--$400~\mathrm{nN}$. The surface was inspected between
scans to assess the modification and monitor possible damage.

Following ironing, AFM and KPFM measurements were repeated.
The before- and after-ironing scans covered overlapping
parts of each flake, although their fields of view were
not necessarily identical. Corresponding regions on MoS$_2$
were selected within the common scanned area. The mean potential of the exposed Au adjacent
to the flake was calculated separately for each KPFM map. Measurements on test electrodes have shown that the KPFM detection mode and stray electric fields can affect the measured potential contrast~\cite{Axt2018}. The mean potential in each region $R$
was calculated as
\begin{equation}
\overline{V}_{R}
=
\frac{1}{N_R}
\sum_{i=1}^{N_R} V_i,
\label{eq:mean_potential}
\end{equation}
where $N_R$ is the number of data points in the region
and $V_i$ is the potential recorded at the $i$th point.

Finally, the same KPFM probe was used to measure a highly
oriented pyrolytic graphite (HOPG) reference~\cite{Markeev2021}.
For the contact-potential convention
$V_{\mathrm{CPD}}=(W_{\mathrm{tip}}-W_{\mathrm{sample}})/e$,
where $e>0$ is the elementary charge, the tip work function $W_{\mathrm{tip}}$
can be estimated from
\begin{equation}
W_{\mathrm{tip}}
=
W_{\mathrm{HOPG}}
+
eV_{\mathrm{HOPG,ref}}.
\label{eq:tip_work_function}
\end{equation}
Here, $W_{\mathrm{HOPG}}$ is the assumed reference work
function and $V_{\mathrm{HOPG,ref}}$ is the mean voltage
measured on HOPG. This relation provides the basis for
removing the common tip contribution. The analysis presented
here uses potentials relative to HOPG, calculated as
\begin{equation}
\overline{V}_{R,\mathrm{corr}}
=
\overline{V}_{R}
-
V_{\mathrm{HOPG,ref}}.
\label{eq:corrected_potential}
\end{equation}
This correction assumes that the probe properties remain
stable during the sample and reference measurements.
The change in the mean MoS$_2$ potential after ironing
was calculated as
\begin{equation}
\Delta\overline{V}
=
\overline{V}_{\mathrm{MoS_2,after,corr}}
-
\overline{V}_{\mathrm{MoS_2,before,corr}}.
\label{eq:before_after}
\end{equation}
A negative value indicates a decrease in the mean potential
in relation to HOPG after ironing. The Au--MoS$_2$ potential contrast was calculated from the two
regional means on each map as
\begin{align}
C^{\mathrm{before}}
&=
\overline{V}_{\mathrm{Au,before,corr}}
-
\overline{V}_{\mathrm{MoS_2,before,corr}},
\label{eq:au_before}
\\
C^{\mathrm{after}}
&=
\overline{V}_{\mathrm{Au,after,corr}}
-
\overline{V}_{\mathrm{MoS_2,after,corr}}.
\label{eq:au_after}
\end{align}
Positive contrast indicates a higher recorded potential
on Au than on MoS$_2$. The change in signed contrast is
\[
\Delta C=C^{\mathrm{after}}-C^{\mathrm{before}}
=\Delta\overline{V}_{\mathrm{Au}}-\Delta\overline{V},
\]
where $\Delta\overline{V}_{\mathrm{Au}}$ is calculated
by subtracting the mean potential of the Au region selected
before ironing from the mean potential of the Au region
selected after ironing.

Topographic profiles exported from selected regions in Gwyddion
were analysed in MATLAB. Distances and heights were expressed
in $\mu\mathrm{m}$ and nm, respectively, and the distance axis
of each profile was shifted to start at zero. The height range
was calculated as $H=z_{\max}-z_{\min}$. The root mean square (RMS) height variation
was evaluated relative to the mean height of each profile:
\[
z_{\mathrm{RMS}}
=\left[\frac{1}{L}\int_0^L\bigl(z(x)-\bar z\bigr)^2\,dx\right]^{1/2},
\qquad
\bar z=\frac{1}{L}\int_0^L z(x)\,dx,
\]
where $L$ is the recorded profile length. These quantities describe
the exported one-dimensional profiles, rather than the areal
roughness of the entire AFM scan. Finite profile length and levelling can affect RMS estimates, as shown for a roughness reference specimen by Nečas et al.~\cite{Necas2020}. No additional vertical alignment,
filtering or interpolation was applied in the MATLAB analysis.

In Figures~\ref{fig:sample1}, \ref{fig:sample2} and~\ref{fig:sample3},
the white dashed rectangles on the AFM maps (a,c) mark the regions
used to extract the mean height profiles. The cyan dashed squares
locate the Au regions used for the KPFM contrasts in
Table~\ref{tab:kpfm_mean_potentials}.

\newgeometry{textwidth=468pt,textheight=710pt,centering,headheight=50pt,headsep=12pt,footskip=18pt}
\begingroup
\captionsetup{skip=6pt,hypcap=false}

\subsection{Sample~1}
\label{sec:sample1}

Before ironing, the flake had an uneven surface with visible wrinkles and bumps
[\hyperlink{afm-panel-a}{Figure~\ref*{fig:sample1}(a)}]. After ironing, the treated region looks smoother
between the rounded bumps [{Figure~\ref*{fig:sample1}(c)}]. The subsequent scans cover the ironing area
and adjacent surface within a smaller field of view. Before ironing, the KPFM map shows small variations in surface potential across the selected region [\hyperlink{kpfm-panel-a}{Figure~\ref*{fig:sample1}(b)}]. In the KPFM map after ironing [{Figure~\ref*{fig:sample1}(d)}], darker regions are interrupted by bright, rounded spots. These spots appear in the same locations
as the rounded bumps in the topography.

In the selected region, the mean height profiles retain substantial height
variations after ironing [\hyperlink{profile-sample1}{Figure~\ref*{fig:profiles1}(a)}].
The profile height range decreases from $8.76$ to $7.10~\mathrm{nm}$ ($18.9\%$),
while the RMS height variation decreases from $1.99$ to $1.80~\mathrm{nm}$
($9.6\%$) [\hyperlink{stats-sample1}{Figure~\ref*{fig:profiles1}(b)}].

The KPFM colour scales differ, so we compare the regional means
in Table~\ref{tab:kpfm_mean_potentials}. Relative to HOPG, the MoS$_2$
potential falls from $-212~\mathrm{mV}$ to $-390~\mathrm{mV}$ ($\Delta\overline{V}=-178~\mathrm{mV}$)
and the Au potential rises from $-241.6~\mathrm{mV}$ to $-64.4~\mathrm{mV}$.
The Au--MoS$_2$ contrast changes sign from $-29~\mathrm{mV}$ to $+326~\mathrm{mV}$
($\Delta C=+355~\mathrm{mV}$).

\begin{mosFigureRow}
    \mosPanel{afm-panel-a}{
        \mosAnnotatedMap{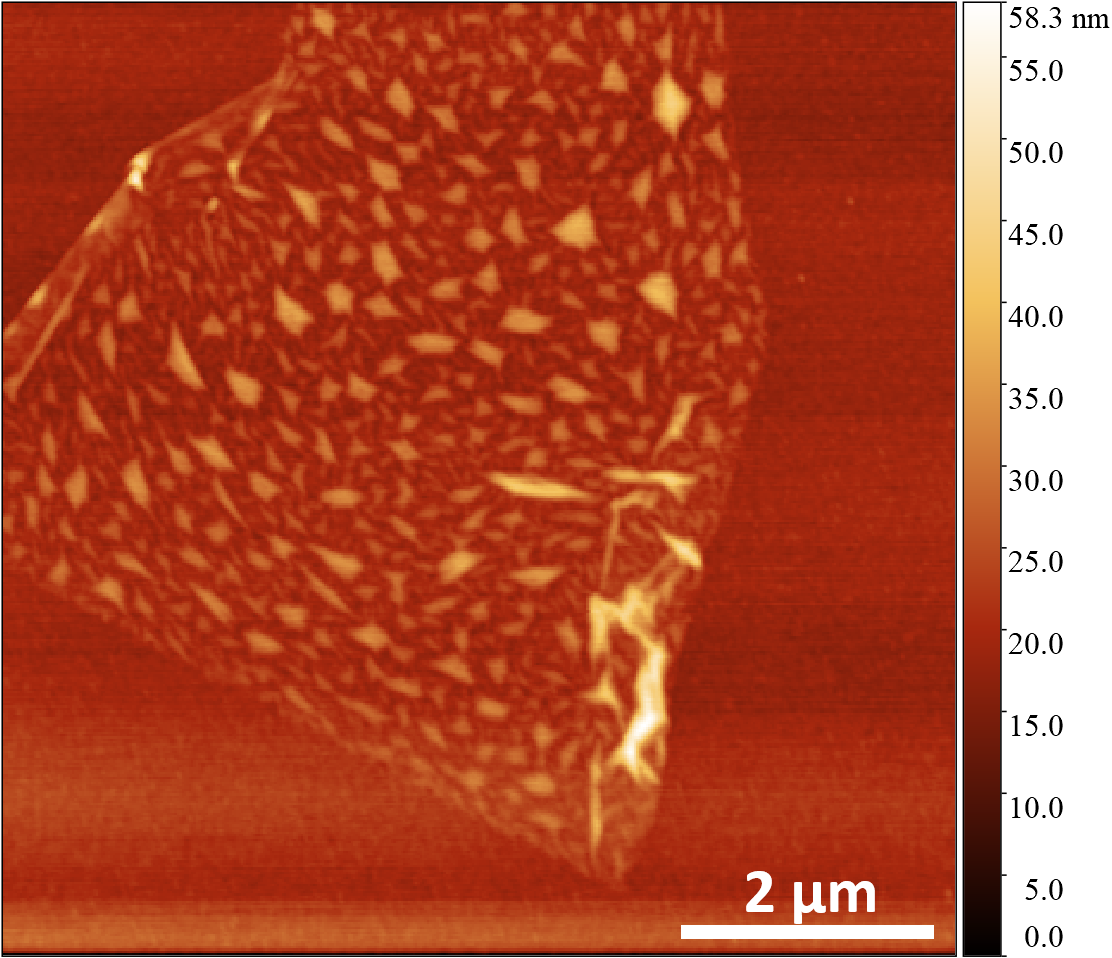}{%
            \ramka{obszar}{36.969}{28.542}{17.237}{14.85}
            \ramka{profilPlus}{34.523}{30.328}{6.811}{1.277}
            \ramka{AuPlain}{42.668}{23.964}{4.0}{4.0}
        }
    }{\textbf{(a)} AFM, before ironing}%
    \hspace{.035\linewidth}%
    \mosPanel{kpfm-panel-a}{\mosAnnotatedMap{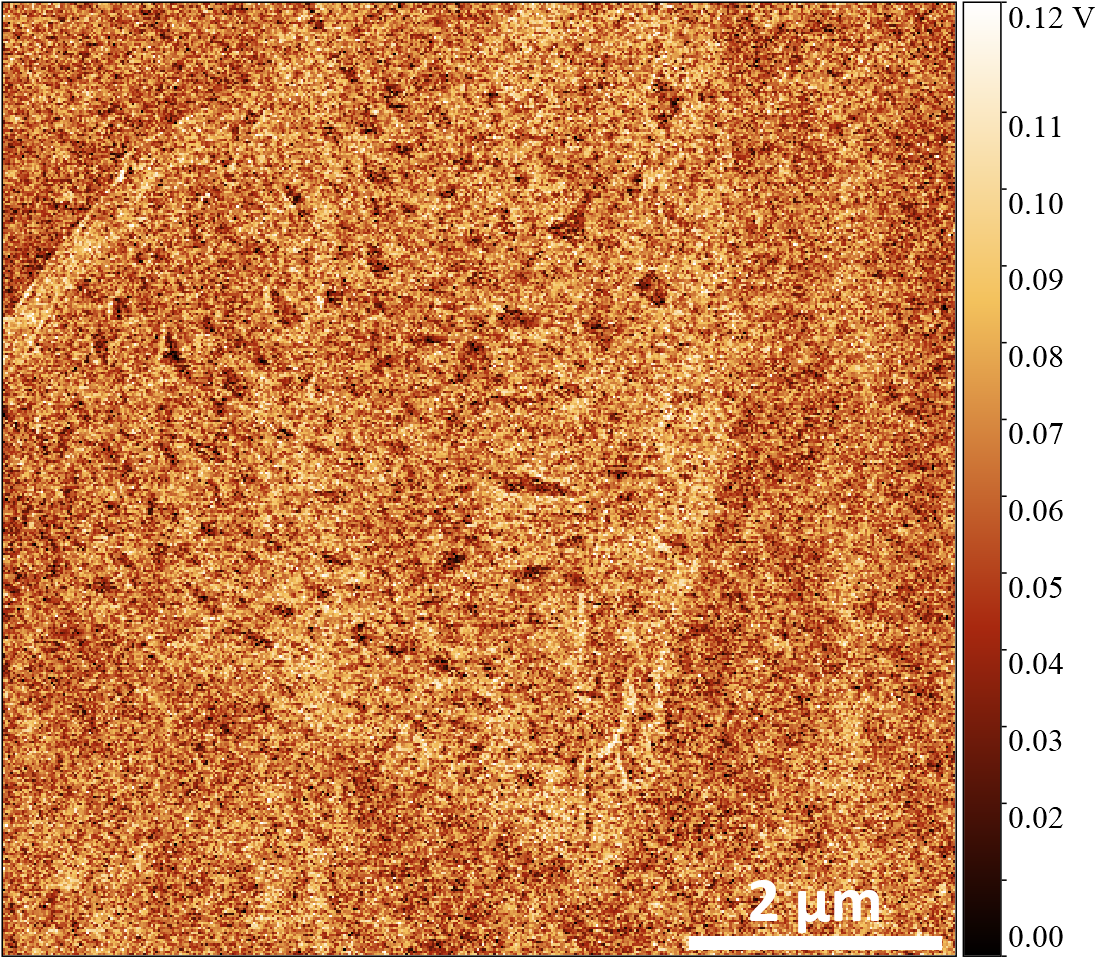}{%
            \ramka{obszar}{36.969}{28.542}{17.237}{14.85}
        }}{\textbf{(b)} KPFM, before ironing}
\end{mosFigureRow}
\begin{mosFigureRow}
    \mosPanel{afm-panel-b}{
        \mosAnnotatedMap{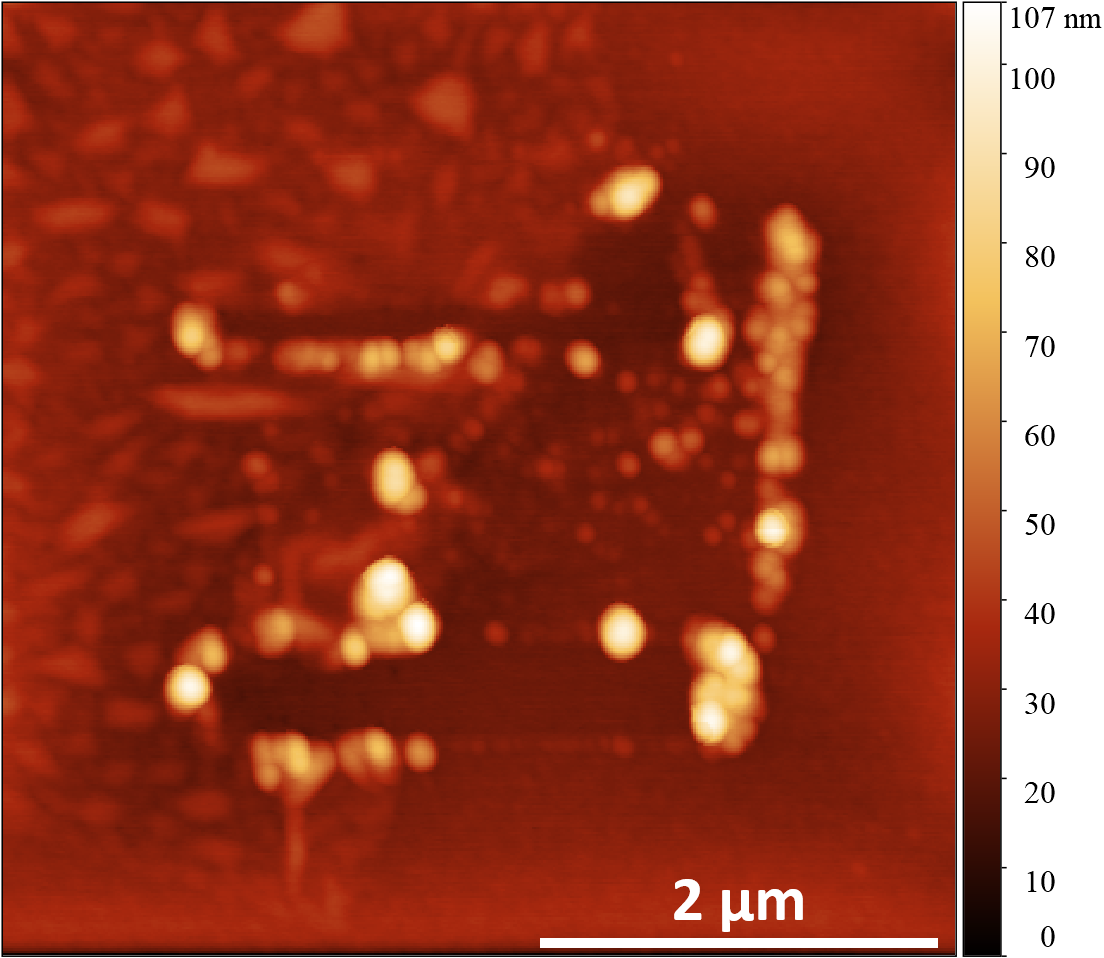}{%
            \ramka{profilPlus}{20.88}{37.168}{14.288}{2.618}
            \ramka{AuPlain}{45.07}{8.322}{5.164}{5.164}
        }
    }{\textbf{(c)} AFM, after ironing}%
    \hspace{.035\linewidth}%
    \mosPanel{kpfm-panel-b}{\mosMap{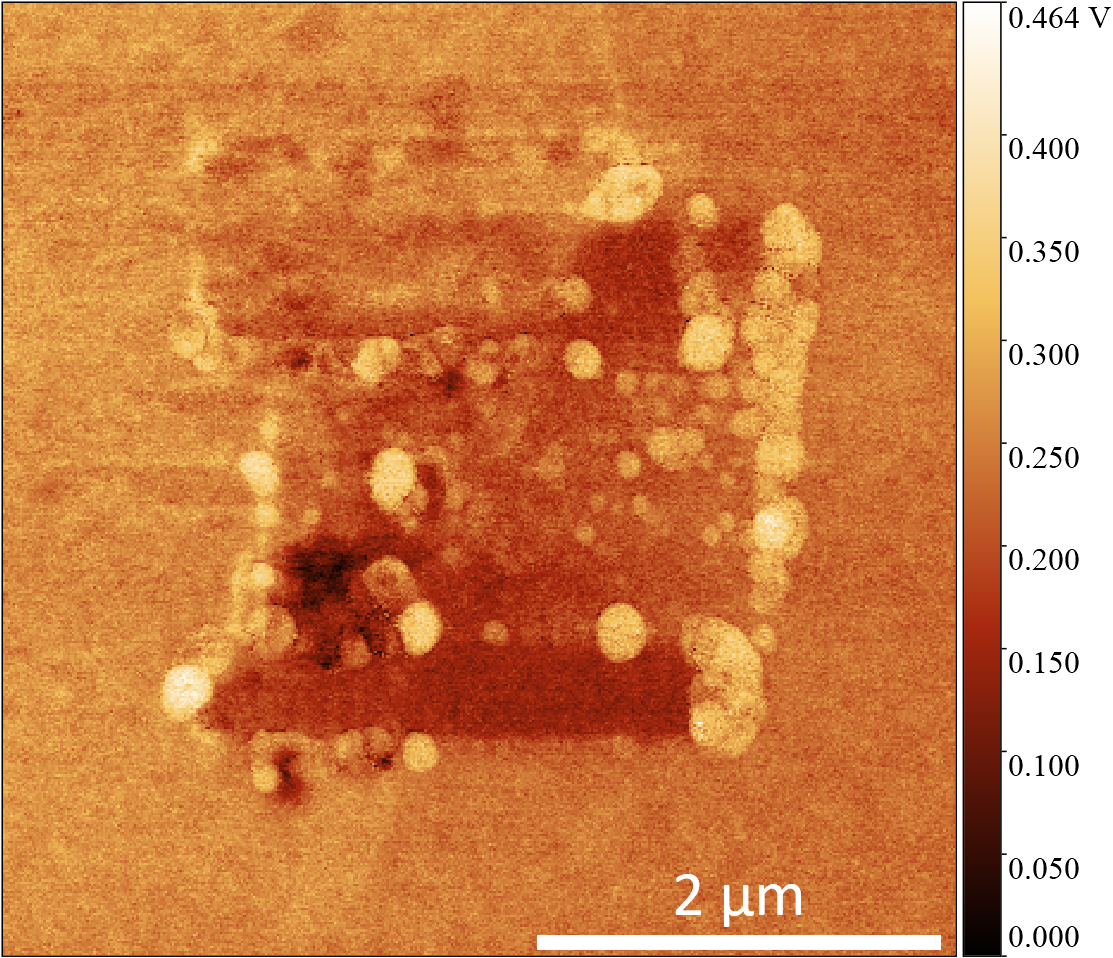}}{\textbf{(d)} KPFM, after ironing}
    \par
    \captionof{figure}{AFM topography (a,c) and KPFM maps (b,d)
    before (a,b) and after (c,d) ironing. White dashed rectangles mark
    the profile regions. Cyan dashed squares mark the Au comparison regions.
    Black dashed rectangles mark the ironing area. Panels (c,d) cover
    a smaller field of view. The KPFM colour scales differ.
    All scale bars represent $2\,\mu\mathrm{m}$ distance.}
    \label{fig:sample1}
\end{mosFigureRow}
\addvspace{3mm}
\begin{mosFigureRow}
    \mosPlotPanel{profile-sample1}{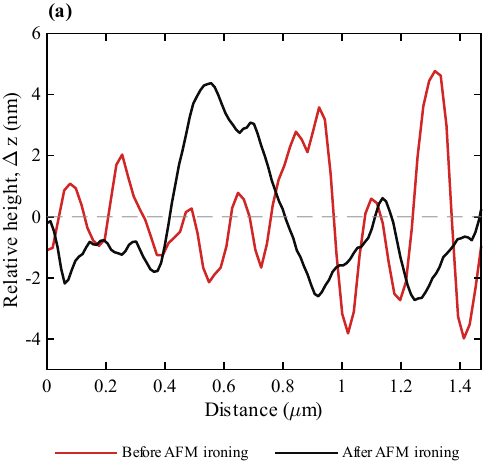}
        {\textbf{(a)} Mean height profiles}%
    \hfill
    \mosPlotPanel{stats-sample1}{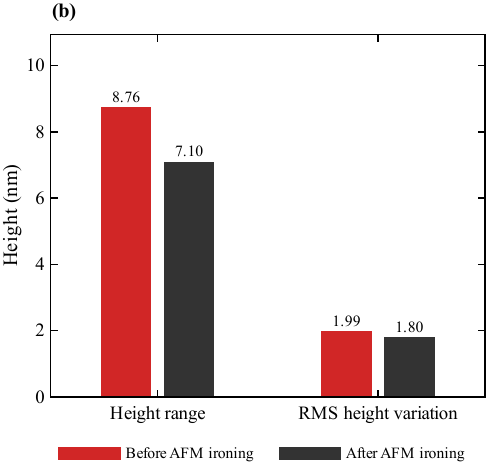}
        {\textbf{(b)} Height range and RMS}\par
    \captionof{figure}{(a) Mean height profiles extracted from the
    white rectangles in Figure~\ref{fig:sample1}(a,c) before and after ironing, respectively.
    (b) Height range and RMS height variation calculated from each profile.}
    \label{fig:profiles1}
\end{mosFigureRow}

\newpage
\subsection{Sample~2}
\label{sec:sample2}

Before ironing, the flake had an uneven surface with visible wrinkles and bumps
[\hyperlink{afm-panel-c}{Figure~\ref*{fig:sample2}(a)}]. After ironing, the treated region looks locally
smoother, with a long, raised strip near its upper edge [{Figure~\ref*{fig:sample2}(c)}]. The KPFM signal
varies across the flake before ironing [{Figure~\ref*{fig:sample2}(b)}]. After ironing, a darker patch has
a bright band along its upper boundary [{Figure~\ref*{fig:sample2}(d)}], in the same place as the long,
raised strip in the topography. Some bumps remain in the after-ironing
profile [\hyperlink{profile-sample2}{Figure~\ref*{fig:profiles2}(a)}], but the height range decreases
from $6.94$ to $2.66~\mathrm{nm}$ and the RMS height variation from $1.67$
to $0.59~\mathrm{nm}$ [\hyperlink{stats-sample2}{Figure~\ref*{fig:profiles2}(b)}].

The mean MoS$_2$ potential relative to HOPG changes from $-80$ to
$-139~\mathrm{mV}$, giving $\Delta\overline{V}=-59~\mathrm{mV}$
[Table~\ref{tab:kpfm_mean_potentials}]. The mean Au potential relative
to HOPG falls from $+7.1$ to $+0.2~\mathrm{mV}$. The Au--MoS$_2$
contrast increases from $+87$ to $+139~\mathrm{mV}$
($\Delta C=+52~\mathrm{mV}$).

\begin{mosFigureRow}
    \mosPanel{afm-panel-c}{
        \mosAnnotatedMap{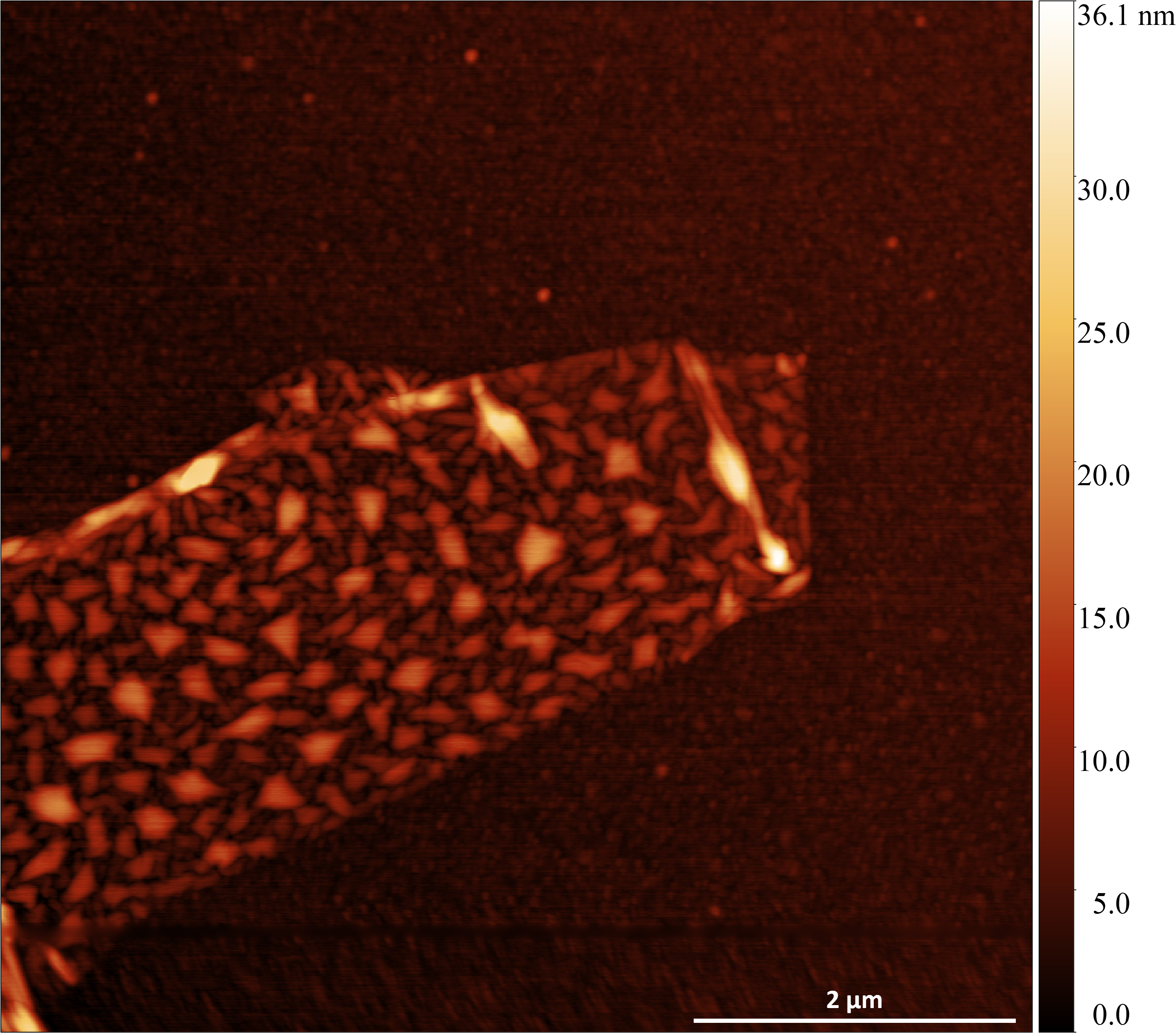}{%
            \ramka{obszar}{32.333}{22.259}{19.525}{19.525}
            \ramka{profil}{29.888}{23.228}{6.85}{5.781}
            \ramka{Au}{42.254}{8.375}{4.0}{4.0}
        }
    }{\textbf{(a)} AFM, before ironing}%
    \hspace{.035\linewidth}%
    \mosPanel{kpfm-panel-c}{
        \mosMap{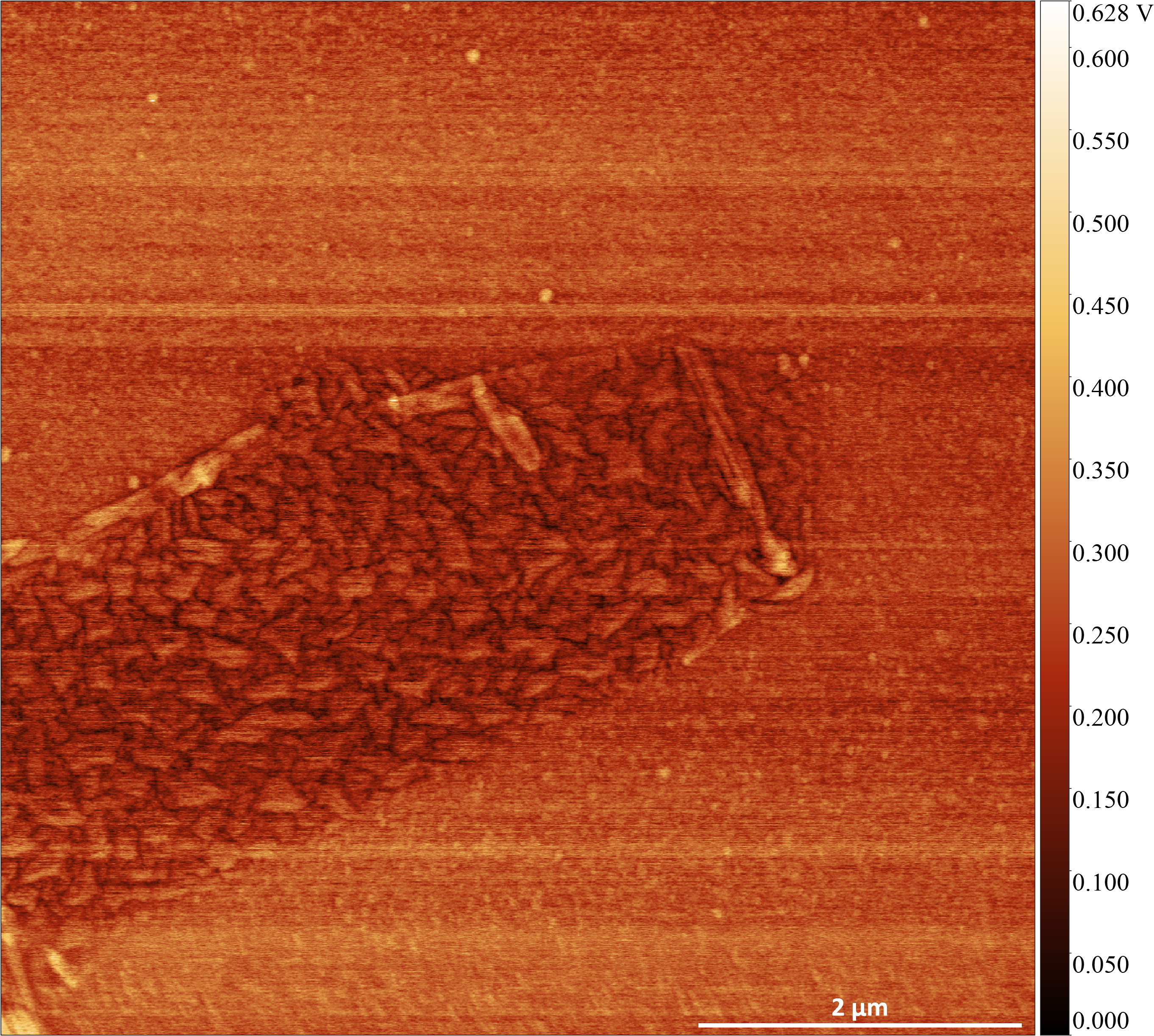}
    }{\textbf{(b)} KPFM, before ironing}
\end{mosFigureRow}
\begin{mosFigureRow}
    \mosPanel{afm-panel-d}{
        \mosAnnotatedMap{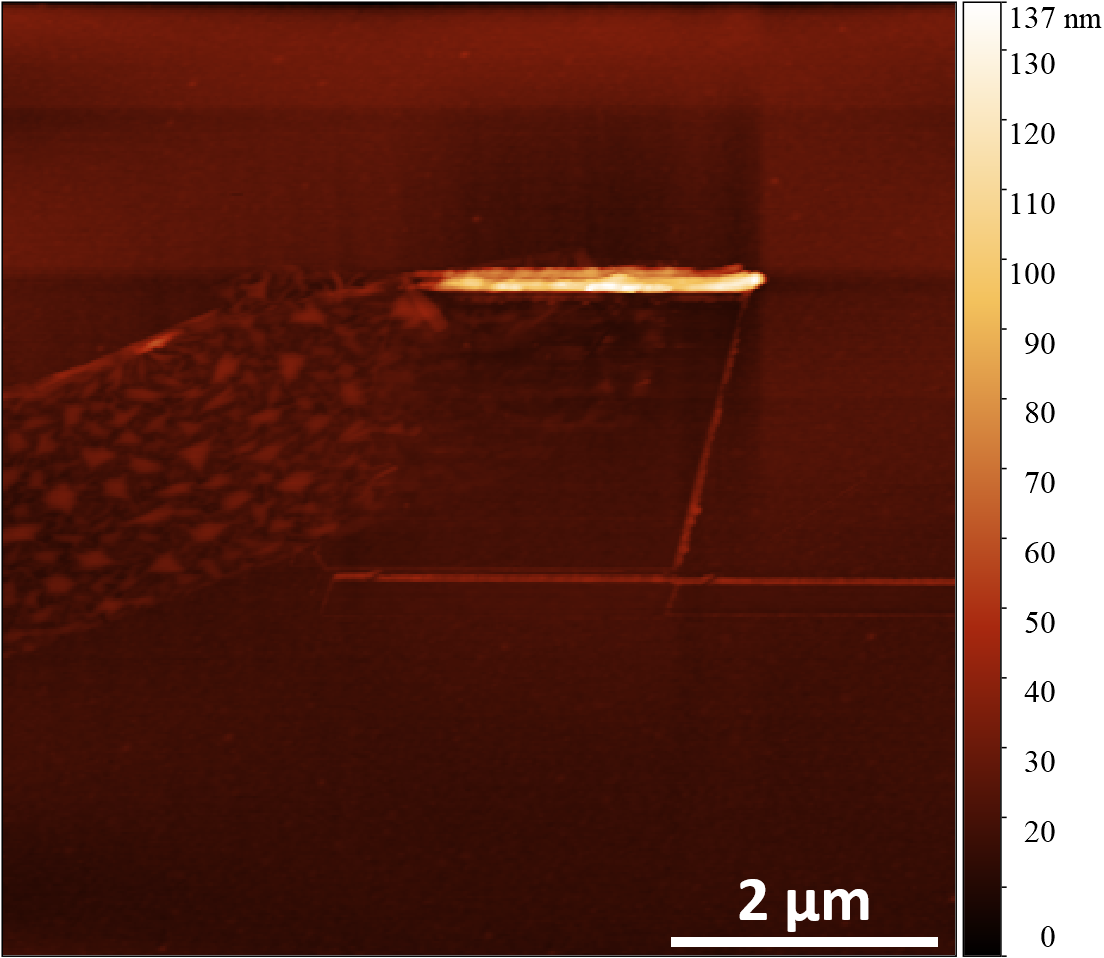}{%
            \ramka{obszar}{29.3}{27.76}{18.52}{15.104}
            \ramka{profil}{26.258}{29.673}{5.454}{4.608}
            \ramka{Au}{42.782}{12.375}{4.0}{4.0}
        }
    }{\textbf{(c)} AFM, after ironing}%
    \hspace{.035\linewidth}%
    \mosPanel{kpfm-panel-d}{
        \mosMap{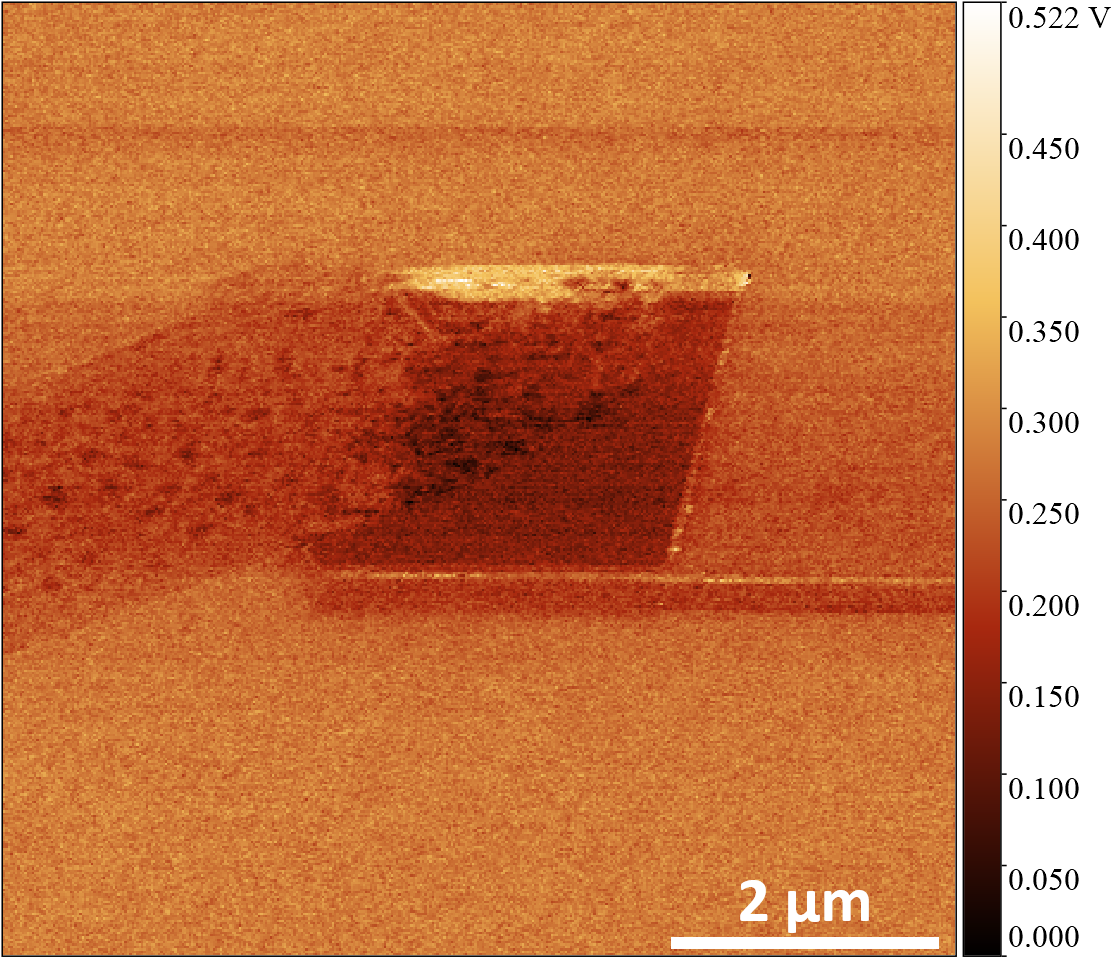}
    }{\textbf{(d)} KPFM, after ironing}
    \par
    \captionof{figure}{AFM topography (a,c) and KPFM maps (b,d)
    before (a,b) and after (c,d) ironing. White dashed rectangles mark
    the profile regions. Cyan dashed squares mark the Au comparison regions.
    Black dashed rectangles mark the ironing area.
    All scale bars represent $2\,\mu\mathrm{m}$ distance.}
    \label{fig:sample2}
\end{mosFigureRow}

\addvspace{3mm}
\begin{mosFigureRow}
    \mosPlotPanel{profile-sample2}{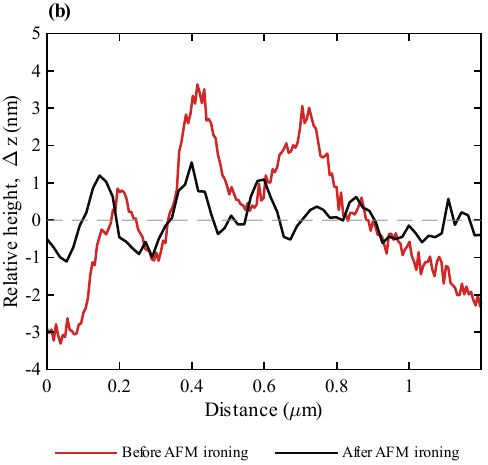}
        {\textbf{(a)} Mean height profiles}%
    \hfill
    \mosPlotPanel{stats-sample2}{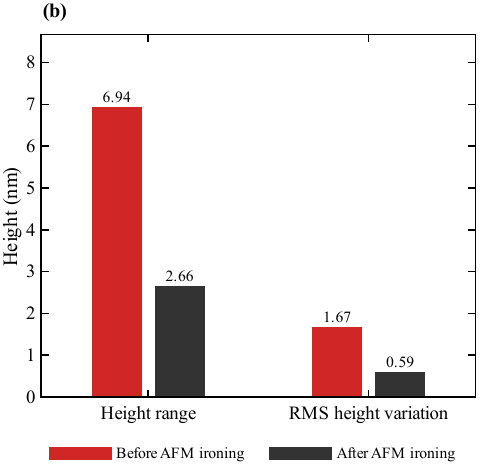}
        {\textbf{(b)} Height range and RMS}\par
    \captionof{figure}{(a) Mean height profiles extracted from the
    white rectangles in Figure~\ref{fig:sample2}(a,c) before and after ironing, respectively.
    (b) Height range and RMS height variation calculated from each profile.}
    \label{fig:profiles2}
\end{mosFigureRow}

\newpage
\subsection{Sample~3}
\label{sec:sample3}

The before-ironing image contains many small raised features
[\hyperlink{afm-panel-e}{Figure~\ref*{fig:sample3}(a)}]. After ironing, the central part looks more even, while a long, narrow feature remains near the right side of the image
[{Figure~\ref*{fig:sample3}(c)}]. Before ironing, the KPFM map shows a darker central region
and a brighter area in the lower left corner [\hyperlink{kpfm-panel-e}{Figure~\ref*{fig:sample3}(b)}].
The KPFM map after ironing shows a relatively uniform central region and a narrow, brighter line in the same part of the image [{Figure~\ref*{fig:sample3}(d)}]. The profile [\hyperlink{profile-sample3}{Figure~\ref*{fig:profiles3}(a)}] already has smaller height variations before ironing than those
of Samples~1 and~2. Local bumps remain after treatment. The height range decreases from $3.13$ to $2.06~\mathrm{nm}$ and the RMS height variation from $0.73$ to $0.44~\mathrm{nm}$
[\hyperlink{stats-sample3}{Figure~\ref*{fig:profiles3}(b)}].

The mean MoS$_2$ potential relative to HOPG changes from $+57.7$ to
$-160.5~\mathrm{mV}$, giving $\Delta\overline{V}=-218~\mathrm{mV}$
[Table~\ref{tab:kpfm_mean_potentials}]. The mean Au potential relative
to HOPG falls from $+219.4$ to $-39.7~\mathrm{mV}$. The Au--MoS$_2$ contrast
therefore decreases from $+162$ to $+121~\mathrm{mV}$
($\Delta C=-41~\mathrm{mV}$).

\begin{mosFigureRow}
    \mosPanel{afm-panel-e}{
        \mosAnnotatedMap{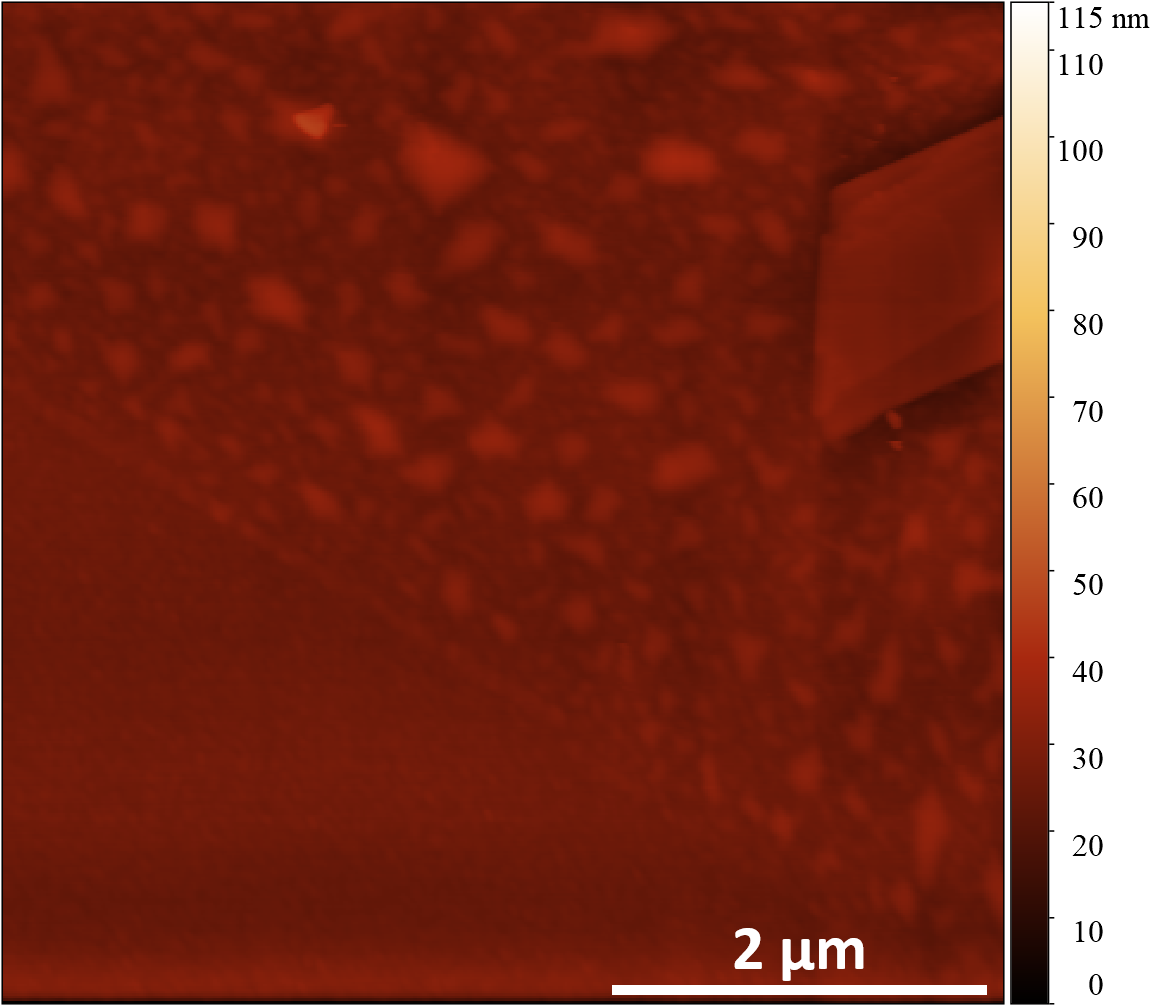}{%
            \ramka{profil}{25.615}{20.346}{6.811}{3.777}
            \ramka{Au}{8.429}{12.875}{5.0}{5.0}
        }
    }{\textbf{(a)} AFM, before ironing}%
    \hspace{.035\linewidth}%
    \mosPanel{kpfm-panel-e}{
        \mosMap{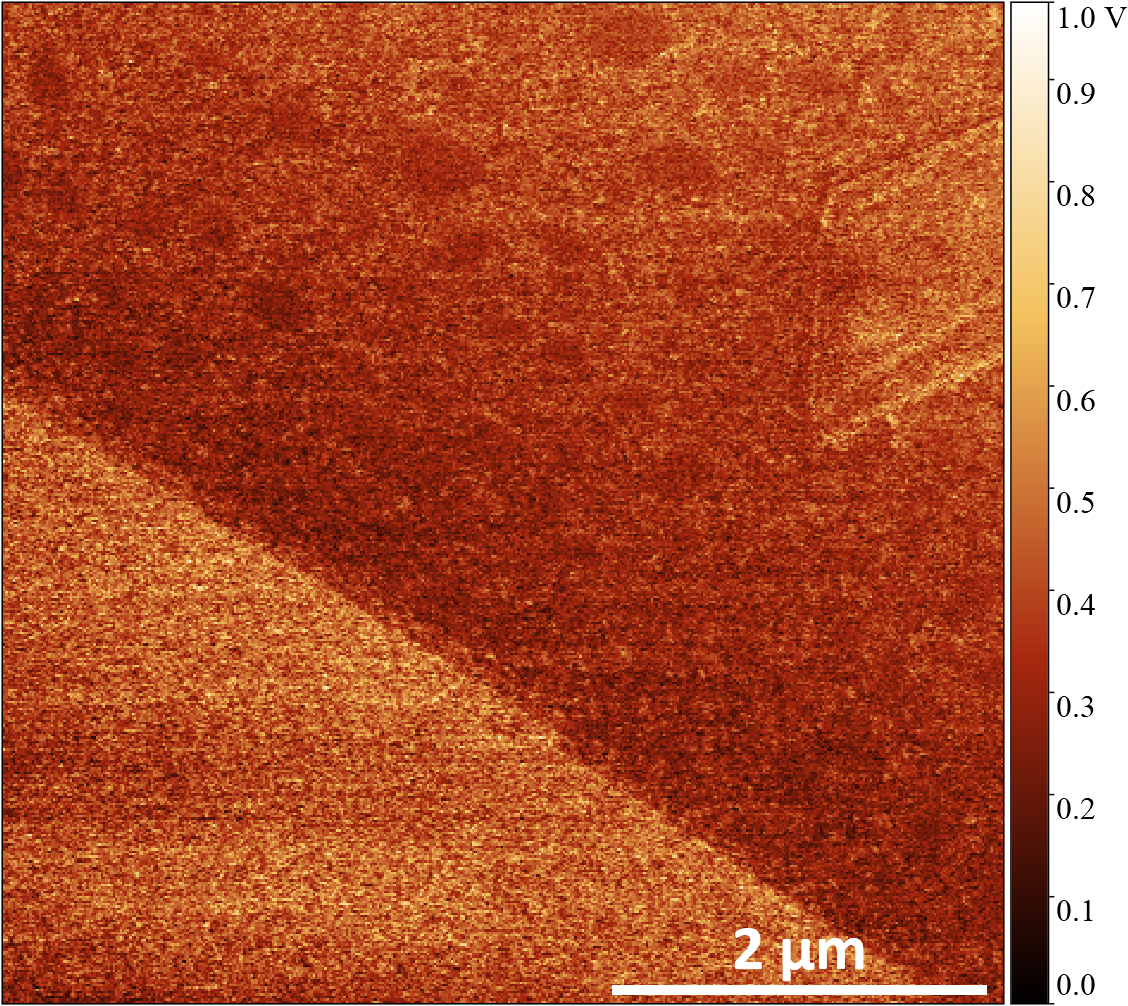}
    }{\textbf{(b)} KPFM, before ironing}
\end{mosFigureRow}
\begin{mosFigureRow}
    \mosPanel{afm-panel-f}{
        \mosAnnotatedMap{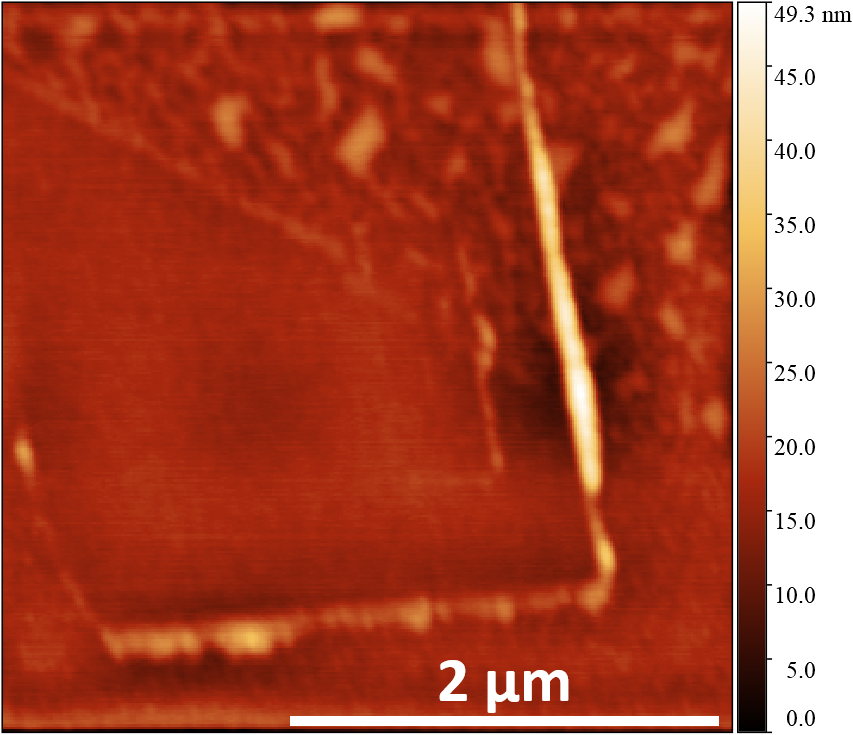}{%
            \ramka{profil}{26.993}{35.171}{9.733}{5.06}
            \ramka{Au}{45.401}{6.426}{5}{5}
        }
    }{\textbf{(c)} AFM, after ironing}%
    \hspace{.035\linewidth}%
    \mosPanel{kpfm-panel-f}{
        \mosMap{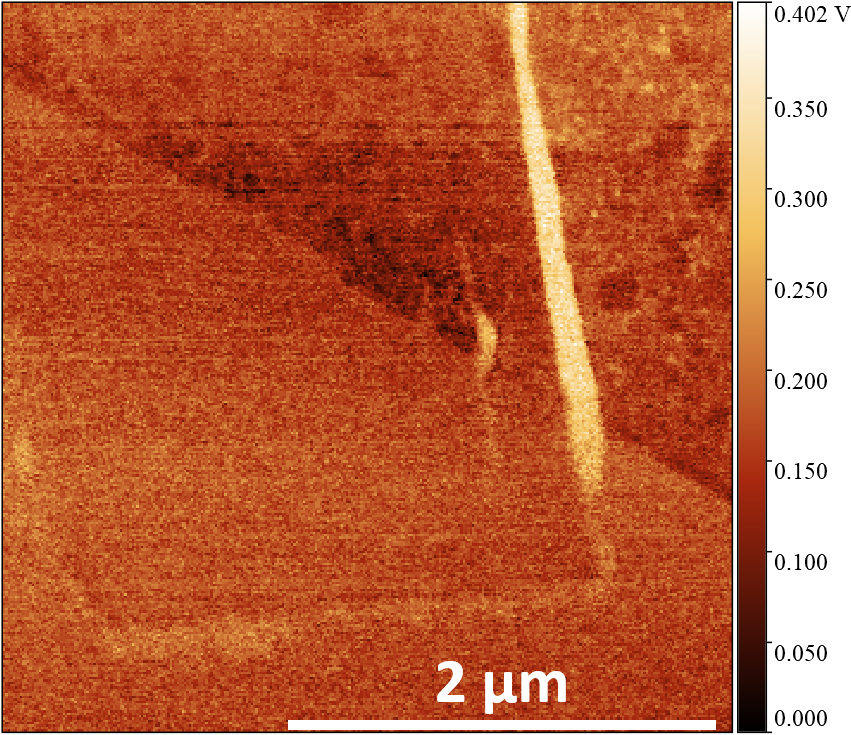}
    }{\textbf{(d)} KPFM, after ironing}
    \par
    \captionof{figure}{AFM topography (a,c) and KPFM maps (b,d)
    before (a,b) and after (c,d) ironing. White dashed rectangles mark
    the profile regions. Cyan dashed squares mark the Au comparison regions.
    Ironing covered nearly the entire scan area, leaving only narrow
    margins along the edges.
    The spatial scale bars represent $2\,\mu\mathrm{m}$ distance.}
    \label{fig:sample3}
\end{mosFigureRow}
\addvspace{3mm}
\begin{mosFigureRow}
    \mosPlotPanel{profile-sample3}{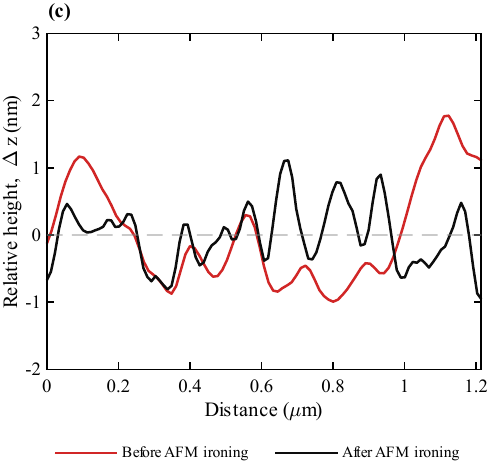}
        {\textbf{(a)} Mean height profiles}%
    \hfill
    \mosPlotPanel{stats-sample3}{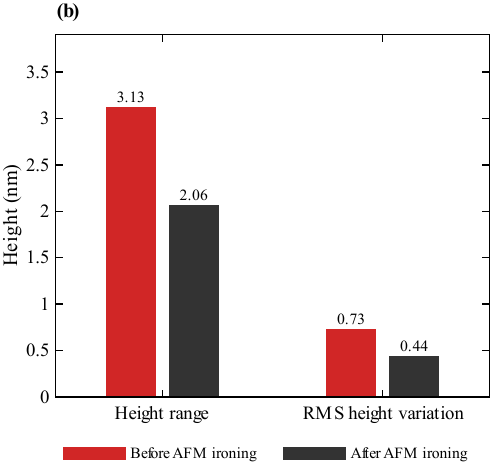}
        {\textbf{(b)} Height range and RMS}\par
    \captionof{figure}{(a) Mean height profiles extracted from the
    white rectangles in Figure~\ref{fig:sample3}(a,c) before and after ironing, respectively.
    (b) Height range and RMS height variation calculated from each profile.}
    \label{fig:profiles3}
\end{mosFigureRow}

\endgroup
\restoregeometry
\subsection{KPFM comparison and interpretation}
\label{sec:kpfm_quantitative}

Table~\ref{tab:kpfm_mean_potentials} summarises the mean KPFM potentials
relative to HOPG and the local Au--MoS$_2$ contrasts. The potential changes
and contrasts follow the definitions in Eqs.~\eqref{eq:before_after}--\eqref{eq:au_after}.
The colour bars in the KPFM panels of Figures~\ref{fig:sample1}, \ref{fig:sample2} and~\ref{fig:sample3} indicate
the recorded Kelvin compensation voltage. Within each KPFM map, darker
colours represent lower voltages and brighter colours represent higher voltages.

\begin{table}[!htbp]
    \centering
    \caption{Mean KPFM potentials of MoS$_2$ relative to HOPG
    and signed Au--MoS$_2$ contrasts before and after AFM ironing.
    All values are in volts. For each map,
    $C=\overline{V}_{\mathrm{Au}}-\overline{V}_{\mathrm{MoS_2}}$.
    Both $\Delta\overline{V}$ and $\Delta C$ are calculated
    as the value after ironing minus the value before ironing.}
    \label{tab:kpfm_mean_potentials}

    \small
    \renewcommand{\arraystretch}{1.25}
    \setlength{\tabcolsep}{4pt}

    \newcommand{\kpfmEntry}[2]{%
        \makebox[3.3em][r]{$#1$}\({}=#2\)}

    \begin{tabularx}{\linewidth}
        {@{}l*{2}{>{\centering\arraybackslash}X}@{}}
        \toprule
        \textbf{Sample}
        & \textbf{MoS$_2$ potential before and after ironing}
        & \textbf{Au--MoS$_2$ contrast before and after ironing} \\
        \midrule

        \multirow{3}{*}{\hyperlink{kpfm-panel-a}{Sample~1}}
        & \kpfmEntry{\overline{V}_{\mathrm{before}}}{-0.212}
        & \kpfmEntry{C^{\mathrm{before}}}{-0.029} \\
        & \kpfmEntry{\overline{V}_{\mathrm{after}}}{-0.390}
        & \kpfmEntry{C^{\mathrm{after}}}{+0.326} \\
        & \kpfmEntry{\Delta\overline{V}}{-0.178}
        & \kpfmEntry{\Delta C}{+0.355} \\
        \midrule

        \multirow{3}{*}{\hyperlink{kpfm-panel-c}{Sample~2}}
        & \kpfmEntry{\overline{V}_{\mathrm{before}}}{-0.080}
        & \kpfmEntry{C^{\mathrm{before}}}{+0.087} \\
        & \kpfmEntry{\overline{V}_{\mathrm{after}}}{-0.139}
        & \kpfmEntry{C^{\mathrm{after}}}{+0.139} \\
        & \kpfmEntry{\Delta\overline{V}}{-0.059}
        & \kpfmEntry{\Delta C}{+0.052} \\
        \midrule

        \multirow{3}{*}{\hyperlink{kpfm-panel-e}{Sample~3}}
        & \kpfmEntry{\overline{V}_{\mathrm{before}}}{+0.058}
        & \kpfmEntry{C^{\mathrm{before}}}{+0.162} \\
        & \kpfmEntry{\overline{V}_{\mathrm{after}}}{-0.161}
        & \kpfmEntry{C^{\mathrm{after}}}{+0.121} \\
        & \kpfmEntry{\Delta\overline{V}}{-0.218}
        & \kpfmEntry{\Delta C}{-0.041} \\
        \bottomrule
    \end{tabularx}

    \par\smallskip
    \begin{minipage}{\linewidth}
        \small
        \textit{Note.} The Au potential was determined separately
        from each KPFM map before and after ironing.
        Differences were calculated before rounding and may differ
        by 0.001~V from those obtained using the displayed values.
    \end{minipage}
\end{table}

The mean MoS$_2$ potential relative to HOPG decreases in all three
samples. The signed Au--MoS$_2$ contrast increases in Samples~1 and~2
and decreases in Sample~3. In Sample~1, the Au and MoS$_2$ potentials
shift in opposite directions, reversing the sign of the contrast
and increasing its magnitude. In Samples~2 and~3, both potentials
decrease. The decrease is greater in MoS$_2$ in Sample~2 and in Au
in Sample~3. Despite the largest drop in the mean MoS$_2$ potential,
Sample~3 shows the smallest change in local contrast
($|\Delta C|=41~\mathrm{mV}$).
The differences in the measured Au potential before and after
ironing may also be a result of changes in the work function
of the KPFM tip due to gradual wear or contamination during
the measurements. A uniform shift in the tip work function
affects both regions of the same KPFM map equally and therefore
cancels out when calculating the local Au--MoS$_2$ potential
contrast.

Topographic changes indicate local flattening and a more concentrated
distribution of raised features after ironing. They are consistent with
the displacement of transfer-related material during contact-mode scanning.
Our interpretation is that ironing partially cleared selected
regions from PDMS residues and concentrated displaced material
in localized accumulations. In Samples~1 and~2, the darker regions are associated
with a reduced residue coverage, while the bright spots and the band
are attributed to accumulated residues. Their higher KPFM
potential may involve a charge trapped in or near the polymer.
Changes in the flake--substrate contact may also contribute
to the observed contrast. Lines extending beyond the ironed areas may also
result from scanning artifacts, rather than only from a buildup
of residues. Although the selected ironing areas were square, the raised
features along their edges appear slightly inclined in
Samples~2 and~3 [Figures~\ref{fig:sample2}(c)
and~\ref{fig:sample3}(c)]. This inclination may result from
gradual lateral drift of the tip relative to the sample due to
thermal expansion of the AFM components during ironing or
subsequent imaging.

Flattening of wrinkles or bubbles may also improve local contact between the
flake and the substrate. The mean values quantify the change in the measured
electrostatic response but do not separate the contributions of residue
redistribution and changes in flake--substrate contact.

\subsection{Changes in profile RMS and surface potential after ironing}
\label{sec:topographic_profiles}

\begin{figure}[!htbp]
    \centering
    \mosGraphic{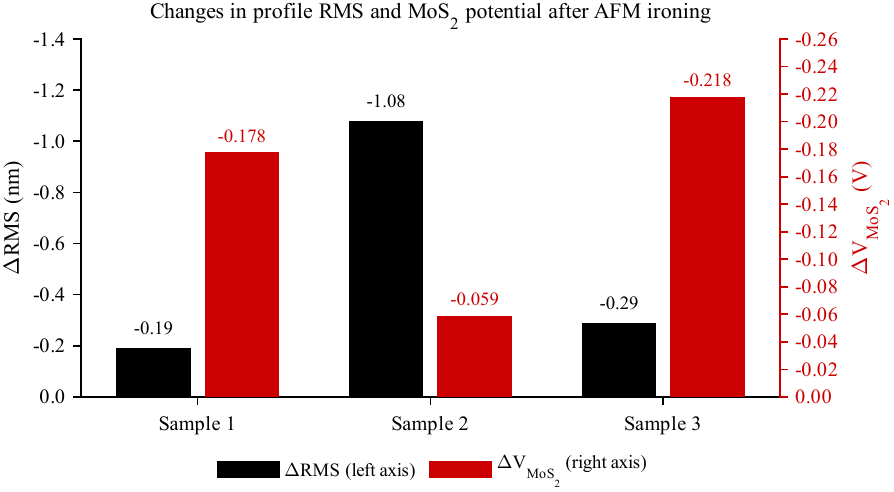}{width=.94\linewidth,height=83mm,keepaspectratio}{.94\linewidth}{70mm}
    \caption{Changes in profile RMS height variation (black, left axis in nm)
    and mean HOPG-referenced MoS$_2$ potential (red, right axis in V).
    Each change is the value after ironing minus the value before ironing.
    Both axes start at zero at the bottom, so taller bars indicate larger decreases.}
    \label{fig:height_summary}
\end{figure}

Figure~\ref{fig:height_summary} compares the change in the RMS height variation
of each selected profile pair with the change in mean MoS$_2$ potential
relative to HOPG (Table~\ref{tab:kpfm_mean_potentials}). Both quantities
decrease in all three samples. Sample~1 shows the smallest decrease in
profile RMS ($0.19~\mathrm{nm}$), with a potential shift of
$-0.178~\mathrm{V}$. Sample~2 shows the largest decrease in RMS
($1.08~\mathrm{nm}$) and the smallest potential shift ($-0.059~\mathrm{V}$).
Sample~3 shows the largest potential shift ($-0.218~\mathrm{V}$),
with a reduction in the profile RMS of $0.29~\mathrm{nm}$.
The three samples show no monotonic relationship between the
reduction in profile RMS and the magnitude of the potential shift.
The RMS values describe the selected height profiles, while the KPFM values
are averages over the analyzed MoS$_2$ regions.

\FloatBarrier

\section{Conclusions}
\label{sec:conclusions}

AFM ironing modified the morphology and surface-potential
distribution of monolayer MoS$_2$ transferred from PDMS on 
Au/Si substrates. The selected topographic profiles showed a decrease in height and a variation of all RMS in the three samples as a result of treatment. All three investigated samples also showed a decrease in the mean KPFM potential in relation to HOPG in the corresponding
MoS$_2$ region.
The magnitude of the local Au--MoS$_2$ contrast increased in
Samples~1 and~2 and decreased in Sample~3.
The topographic images showed local flattening accompanied
by localized raised features, which coincided with regions
with a higher KPFM potential. The selected topographic profiles
also showed a decrease in both the height range and the variation of the RMS height
in all three samples.

Together, these observations support the interpretation that
ironing partially cleared the treated regions by displacing
PDMS residues and concentrating them in localized accumulations.
Changes in the contact between the flake and the substrate
may also contribute to the measured potential shifts.
The results therefore support the use of AFM ironing for
local modification of transferred MoS$_2$ surfaces, although the relative contributions of residue redistribution and changes
in flake--substrate contact remain unresolved.
Comparing KPFM maps with the corresponding topography is
essential to interpret these changes.


\section*{CRediT authorship contribution statement}

\noindent
\textbf{Aleksander Kusz:} Data curation, Formal analysis,
Investigation, Resources, Software, Visualization,
Writing -- original draft.
\textbf{Agata Zielińska:} Resources, Validation,
Writing -- review \& editing.
\textbf{Mariusz Ciorga:} Conceptualization, Funding acquisition,
Methodology, Project administration, Resources, Supervision,
Validation, Writing -- review \& editing.


\section*{Data availability}

The AFM and KPFM measurement data supporting the findings
of this study are available from the corresponding author
upon reasonable request.


\section*{Acknowledgements}

This work was supported by the National Science Centre,
Poland, under grant No.~2022/45/B/ST5/04292.


\end{document}